\documentclass[aps,prl,twocolumn,floatfix,showpacs,showkeys,footinbib,amsmath,amssymb,superscriptaddress]{revtex4-2}

\usepackage{graphicx,color}
\usepackage{verbatim}
\usepackage{amssymb}   
\usepackage{amsmath}
\usepackage{amsfonts}
\usepackage{mathdots}
\usepackage{braket}
\usepackage{bm}
\usepackage{bbm}

\usepackage{soul}
\usepackage{pifont}

\PassOptionsToPackage{colorlinks=true,
	linkcolor=blue,
	citecolor=blue,
	urlcolor=blue}{hyperref}
\usepackage{hyperref}

\begin{document}

\title{Symmetry-Driven Electrical Control of Majorana Fusion and Braiding via Altermagnetism}

\author{Wei Tu}
\affiliation{Eastern Institute for Advanced Study, Eastern Institute of
Technology, Ningbo, Zhejiang 315200, China}
\affiliation{Department of Physics, University of Science and Technology of China, Hefei, Anhui 230026, China}

\author{Richang Huang}
\affiliation{Eastern Institute for Advanced Study, Eastern Institute of
Technology, Ningbo, Zhejiang 315200, China}

\author{Ziye Zhu}
\affiliation{Eastern Institute for Advanced Study, Eastern Institute of
Technology, Ningbo, Zhejiang 315200, China}

\author{Xunkai Duan}
\affiliation{Eastern Institute for Advanced Study, Eastern Institute of
Technology, Ningbo, Zhejiang 315200, China}

\author{Yongliang Hu}
\affiliation{Eastern Institute for Advanced Study, Eastern Institute of
Technology, Ningbo, Zhejiang 315200, China}

\author{Xianzhang Chen}
\affiliation{Eastern Institute for Advanced Study, Eastern Institute of
Technology, Ningbo, Zhejiang 315200, China}

\author{Wei Qin}
\affiliation{Department of Physics, University of Science and Technology of China, Hefei, Anhui 230026, China}
\affiliation{International Center for Quantum Design of Functional Materials (ICQD), Hefei National Research Center for Physical Sciences at Microscale, University of Science and Technology of China, Hefei 230026, China}

\author{Zhenyu Zhang}
\affiliation{International Center for Quantum Design of Functional Materials (ICQD), Hefei National Research Center for Physical Sciences at Microscale, University of Science and Technology of China, Hefei 230026, China}
\affiliation{Hefei National Laboratory, University of Science and Technology of China, Hefei 230088, China}

\author{Tong Zhou}
\email{tzhou@eitech.edu.cn}
\affiliation{Eastern Institute for Advanced Study, Eastern Institute of
Technology, Ningbo, Zhejiang 315200, China}

\date{\today }

\begin{abstract}
Fusion and braiding of Majorana zero modes (MZMs) are central to establishing their non-Abelian nature and harnessing it for topological quantum computing. These operations require local control of superconducting topology, commonly achieved by electrically tuning the chemical potential. However, disorder-induced potential inhomogeneities complicate such tuning, while gate voltages often simultaneously modify other parameters governing the topological phase, hindering precise MZM control. Here we reveal how magnetic crystal symmetry provides a distinct route to electrical manipulation of MZMs by controlling the spin splitting itself. Combining symmetry analysis, tight-binding models, and first-principles calculations, we show how an electric field transforms a spin-degenerate antiferromagnet into an altermagnet, allowing for continuous tuning and reversal of its characteristic momentum-alternating spin splitting. Integrating such electric-field-controllable altermagnets into planar Josephson junctions enables electrically driven topological transitions and the emergence of MZMs without an applied Zeeman field. Remarkably, through tailored sequences of local gate voltages, we translate electrical control of spin splitting into spatial control of MZMs, thereby establishing protocols for their fusion and braiding in two-dimensional junction networks. Our findings establish a symmetry-driven control principle for topological superconductivity, bridging electrically tunable altermagnetism and programmable Majorana networks.
\end{abstract}

\maketitle
Majorana zero modes (MZMs), with their nonlocal encoding of quantum information and non-Abelian statistics, offer a promising route toward fault-tolerant topological quantum computing~\cite{Sarma2015:npjQI,Aasen2016:PRX,Nayak2008:RMP,Flensberg2021:NRM,Qi2011:RMP}. Semiconductor--superconductor heterostructures, ranging from one-dimensional nanowires~\cite{Lutchyn2010:PRL,Stanescu2011:PRB,Alicea2011:NP,Mourik2012:Science,Deng2016:Science,Prada2020:NRP} to two-dimensional planar Josephson junctions (PJJs)~\cite{Pientka2017:PRX,Hell2017:PRL,Ren2019:Nature,Fornieri2019:Nature,Dartiailh2021:PRL,Zhou2020:PRL,Huang2025:arxiv,Zhou2022:NC,Pekerten2022:PRB,Pekerten2024:APL,Schiela2024:PRXQuantum,Paudel2025:PRB}, have emerged as versatile platforms for realizing MZMs. Accessing their defining non-Abelian statistics, however, remains an outstanding challenge, requiring precise control over the creation, motion, fusion, and braiding of MZMs~\cite{Flensberg2021:NRM}.

\begin{figure}[ht!]
\includegraphics[width=0.9\columnwidth]{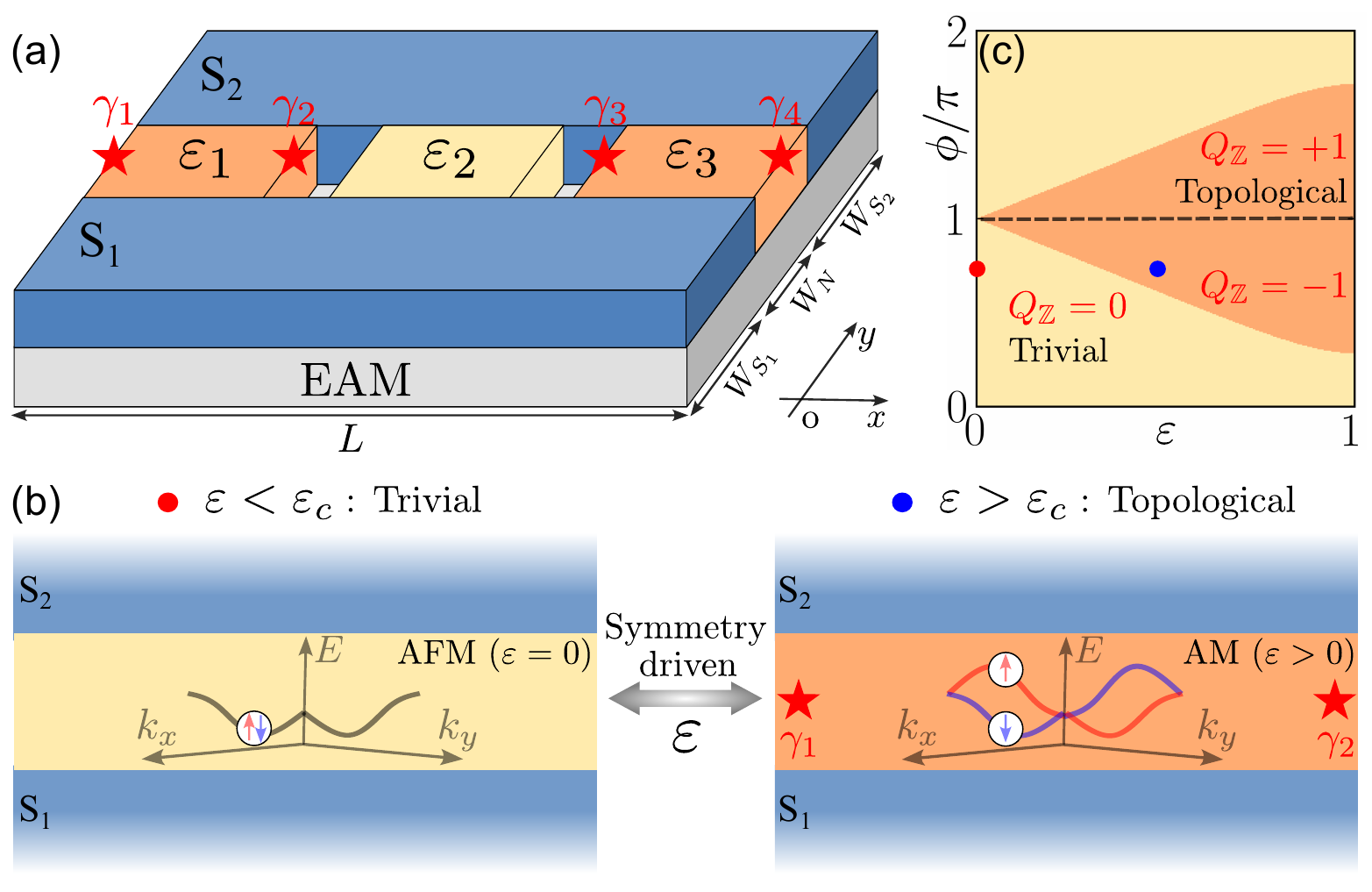}
\caption{\label{fig1}Symmetry-driven electrical control of topological superconductivity in an EAMJJ. (a) Two $s$-wave superconductors ($S_{1,2}$, blue), with phase difference $\phi$, on an EAM (gray). Mini gates control local out-of-plane electric fields $\varepsilon_{1,2,3}$, defining topological (orange) and trivial (yellow) segments in the uncovered channel and the locations of MZMs (stars). The superconducting strips and normal region have widths $W_{S_{1},S_{2}}$ and $W_N$, respectively. (b) Electric-field-induced transformation from a spin-degenerate AFM at $\varepsilon=0$ to an AM at $\varepsilon>0$. At the chosen $\phi$, increasing $\varepsilon$ across $\varepsilon_c$ drives a topological transition, as indicated by the red and blue dots in (c). (c) Schematic phase diagram characterized by the winding number $Q_{\mathbb{Z}}$.}
\end{figure}

The key to these operations is local and temporal control of topological superconductivity (TSC). Many gate-based proposals exploit changes in the chemical potential to move the boundaries between topological and trivial regions~\cite{Prada2020:NRP,Alicea2011:NP,Zhou2022:NC}. While powerful, this approach faces several practical challenges. Spatial variations of the electrostatic potential arising from disorder and imperfections at semiconductor--superconductor interfaces complicate precise control of the local chemical potential and can generate unwanted low-energy states~\cite{Pan2020:PRR,Woods2018:PRB}. Moreover, by redistributing electronic wave functions, gate voltages can alter not only the chemical potential but also the occupation of transverse subbands, the induced superconducting gap, and the effective $g$ factor~\cite{Antipov2018:PRX}. As a result, tuning the chemical potential can simultaneously modify several parameters governing the topological phase. These challenges motivate a complementary route: electrically controlling the spin splitting that drives TSC rather than relying solely on shifts of the chemical potential.

Spin splitting, like the chemical potential, is a key parameter governing TSC~\cite{Prada2020:NRP,Pientka2017:PRX}. In conventional semiconductor--superconductor devices, however, the required spin splitting is typically introduced by an applied magnetic field, which is difficult to modulate rapidly and locally across a junction network~\cite{Prada2020:NRP}. This limitation is particularly relevant to Majorana operations, which must be sufficiently slow to avoid excitations across the protecting gap, yet fast compared with the fermion-parity lifetime~\cite{Aasen2016:PRX,Zhou2022:NC}. Furthermore, magnetic fields can suppress superconductivity and impose stringent constraints on the geometry and relative orientation of interconnected junctions~\cite{Zhou2020:PRL,Huang2025:arxiv,Dartiailh2021:PRL}. Electrical control of spin splitting without an applied Zeeman field would thus provide a highly desirable alternative for manipulating MZMs.

Altermagnets (AMs), characterized by momentum-dependent spin splitting $\Delta E_{S}(\mathbf{k})$ despite vanishing net magnetization, offer new opportunities to achieve such control~\cite{Smejkal2022:PRX,Bai2024:AFM,Song2025:NRM,Jungwirth2026:Nature}. This unconventional spin splitting enables a variety of superconducting phenomena~\cite{Zhang2024:NC,Peihao_Fu_PRL_AMSC,Janus2026:arxiv}, including TSC without an applied Zeeman field~\cite{Zhu2026:PRL,Ghorashi2024:PRL,Zhu2023:PRB,Li2023:PRB,Yang2026:npjQM,Alam2026:PRB,Sharma2026:arxiv,Hao2026:arxiv,Hodge2026:APSopen}. Of particular relevance here is another distinctive feature of AMs: their spin splitting is governed by the crystal symmetry relating the opposite-spin sublattices. Recent advances in magnetoelectric coupling have revealed how modifying these symmetries can electrically switch on and off, or reverse $\Delta E_{S}(\mathbf{k})$~\cite{Duan2025:PRL,Zhu2025:nanolett,Wang2025:nanolett,Gu2025:PRL,Sun2026:NM,Zhu2025:SCPMA,Zhu2025:arxiv,Chen2026:arxiv,Zhu2026:NSR,Sun2025:AM}. Such electric-field-controllable altermagnets (EAMs) thus provide a means of locally tuning spin splitting without requiring a reorientation of the ordered moments.

In this work, we propose EAM-based PJJs (EAMJJs) for symmetry-driven electrical control of TSC and manipulation of MZMs [Fig.~\hyperref[fig1]{1(a)}]. The PJJ geometry is particularly advantageous: the uncovered channel between the superconducting electrodes provides direct local gate access to the region hosting low-energy Andreev states~\cite{Pientka2017:PRX,Zhou2022:NC,Javad_nanoletters2021}. Moreover, dual-gate architectures, well established in two-dimensional systems~\cite{Li2016:NN,Li2018:S}, offer the possibility of tuning the out-of-plane electric field and hence the spin splitting while minimizing changes in the chemical potential. Combining symmetry analysis, a tight-binding model, and first-principles calculations, we demonstrate how an out-of-plane electric field $\varepsilon$ induces a tunable and reversible $\Delta E_{S}(\mathbf{k})$ in otherwise spin-degenerate antiferromagnets (AFMs) [Fig.~\hyperref[fig1]{1(b)}]. In a phase-biased EAMJJ, the resulting spin splitting drives transitions between trivial and topological superconductivity [Fig.~\hyperref[fig1]{1(c)}]. We further identify the role of junction symmetry in establishing a global gap protecting the MZMs. Exploiting electrically defined topological and trivial segments, we design protocols for Majorana fusion and braiding in straight and cross-shaped EAMJJs. These findings extend the role of AMs beyond providing the spin splitting needed for TSC: their electrically tunable magnetic symmetry provides a locally addressable means of manipulating MZMs.

\begin{figure}[t]
\includegraphics[width=0.9\columnwidth]{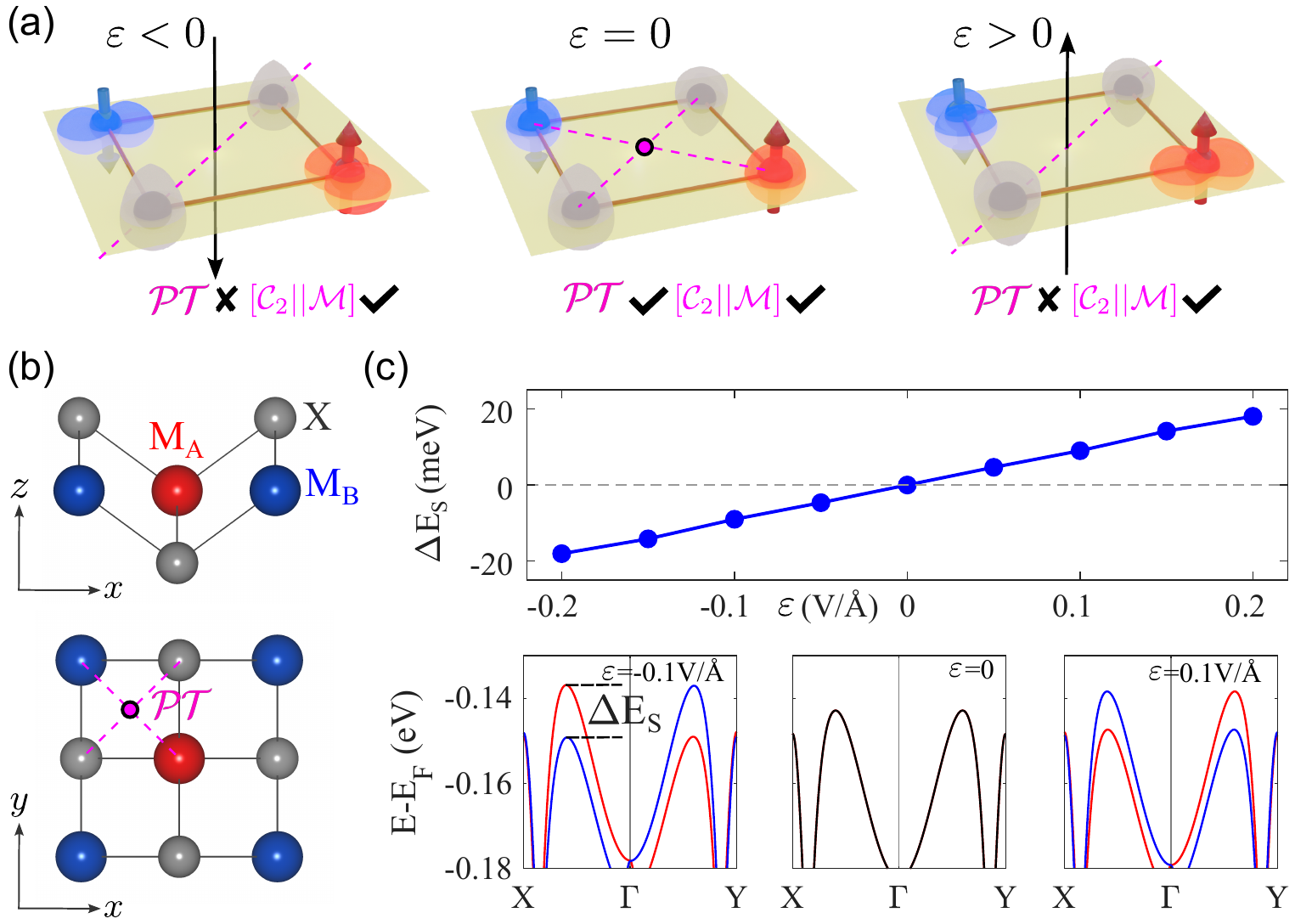}
\caption{\label{fig2}Electrically tunable altermagnetic spin splitting. (a) Symmetry-driven switching between AFM and AM states. Red and blue spheres denote magnetic atoms with opposite spins; gray spheres denote nonmagnetic atoms. An electric field $\varepsilon$ breaks $\mathcal{PT}$ while preserving $\mathcal{C}_{2} \parallel \mathcal{M}$. (b) Side and top views of two-dimensional buckled litharge compounds $MX$, where $M$ and $X$ denote transition-metal and chalcogen or halogen atoms, respectively. (c) Calculated $\varepsilon$-dependent $\Delta E_S$ in monolayer MoBr and corresponding spin-resolved bands.}
\end{figure}

\begin{figure*}[t]
\includegraphics[width=0.9\textwidth]{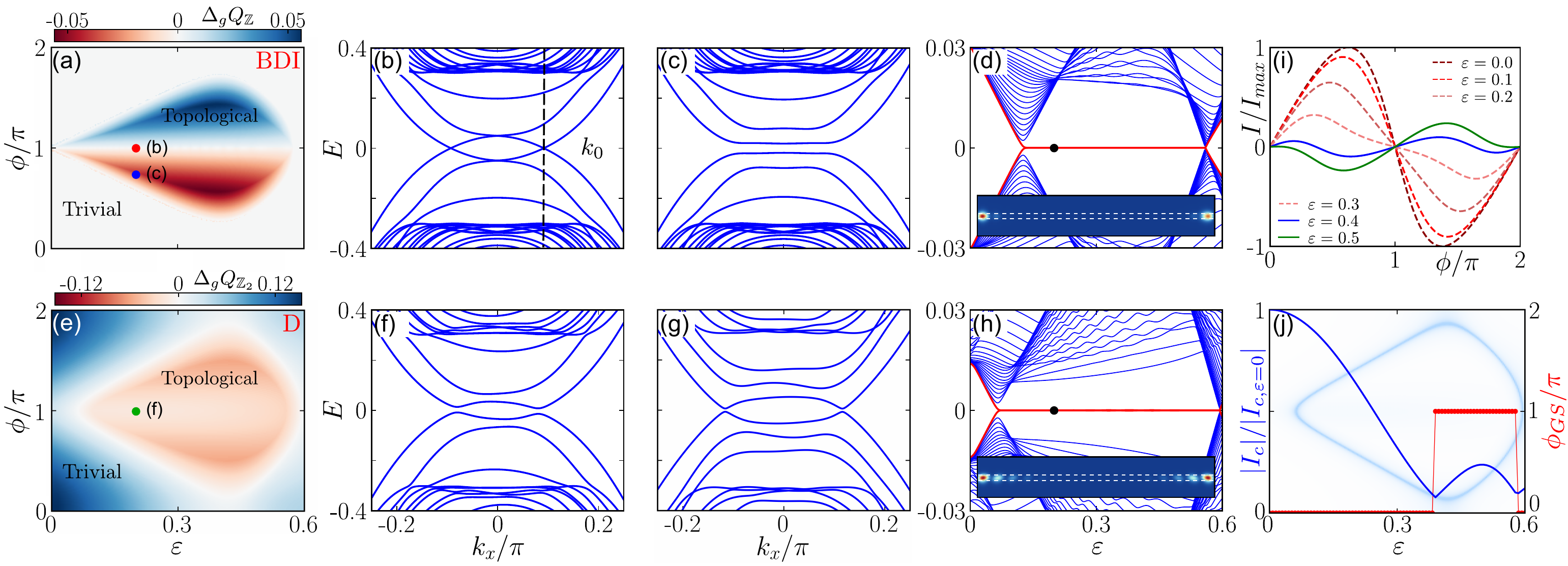}
\caption{\label{fig3}Electrically controlled TSC and Josephson response in EAMJJs. (a) Phase diagram for symmetric superconducting strips (class BDI), showing the product of the global excitation gap $\Delta_g$ and winding number $Q_{\mathbb{Z}}$. (b,c) Bulk spectra at $\varepsilon=0.2$ for $\phi=\pi$ and $3\pi/4$, respectively, as marked in (a). (d) Spectrum of a finite junction ($L=200$) versus $\varepsilon$ at $\phi=3\pi/4$. (e,f) Counterparts of (a,b) for unequal pairing amplitudes (class D), characterized by the $\mathbb{Z}_2$ invariant $Q_{\mathbb{Z}_2}$. (g) Counterpart of (b) for unequal superconducting-strip widths, $W_{S_1}=10$ and $W_{S_2}=3$, at $\varepsilon=0.4$. (h) Finite-junction spectrum versus $\varepsilon$ for the parameters in (f). Insets in (d,h) show the MZM probability densities at $\varepsilon=0.2$ (black dots). (i) Current--phase relations of the class-D junction at different $\varepsilon$. (j) Normalized critical-current magnitude $|I_c|$ (blue curve) and ground-state phase $\phi_{\mathrm{GS}}$ (red dots) versus $\varepsilon$; the light blue background traces the gapless phase boundaries in (e). We use $\Delta_1=\Delta_2=0.3$ in (a--d,g) and $\Delta_1=0.3$, $\Delta_2=0.6$ in (e,f,h--j). Here $\varepsilon$ is in units of $t/\alpha$; other parameters are given in the text.}
\end{figure*}

The symmetry mechanism underlying EAMs is illustrated in Fig.~\hyperref[fig2]{2(a)}. In the absence of an electric field ($\varepsilon=0$), the combined space-inversion and time-reversal symmetry $\mathcal{PT}$ enforces spin degeneracy in the AFM~\cite{Smejkal2022:PRX}. Applying an out-of-plane $\varepsilon$ redistributes charge and alters the nonmagnetic environments of the opposite-spin sublattices. This breaks inversion symmetry, while preserving the spin symmetry $[\mathcal{C}_{2}\parallel\mathcal{M}]$ relating these sublattices, where $\mathcal{C}_{2}$ denotes a $\pi$ rotation in spin space and $\mathcal{M}$ a spatial mirror operation. Lifting the $\mathcal{PT}$-enforced spin degeneracy thus transforms the conventional AFM into an AM with momentum-dependent $\Delta E_{S}(\mathbf{k})$. Reversing $\varepsilon$ interchanges the field-induced asymmetry and, consequently, reverses the spin splitting.

To demonstrate the material realization of this mechanism, we perform first-principles calculations for two-dimensional buckled litharge compounds $MX$ [Fig.~\hyperref[fig2]{2(b)}], which have been widely explored theoretically and experimentally~\cite{Wang2025:nanolett,Cui2026:arxiv,Wei2023:NC}. Taking monolayer MoBr as a representative example, we find that the spin-degenerate bands at $\varepsilon=0$ acquire a characteristic AM spin splitting upon applying $\varepsilon$ [Fig.~\hyperref[fig2]{2(c)}]. The magnitude of $\Delta E_S$ increases nearly linearly with $|\varepsilon|$, approaching $20~\mathrm{meV}$ at $|\varepsilon|=0.2~\mathrm{V}/\text{\AA}$ for the selected bands. Moreover, $\Delta E_S$ changes sign upon reversing $\varepsilon$, in agreement with the symmetry analysis. Similar electrically induced spin splitting is found in a broader family of $MX$ compounds [Fig.~S2 of the Supplemental Material (SM)~\cite{SM}], illustrating the generality of this mechanism.

To clarify the microscopic origin of this electrically tunable spin splitting, we employ a tight-binding (TB) Hamiltonian~\cite{Duan2025:PRL,Zhu2025:nanolett,Wang2025:nanolett}
\begin{equation}
H(\mathbf{k})=
\begin{pmatrix}
H_M&T(\mathbf{k})\\
T^\dagger(\mathbf{k})&H_N
\end{pmatrix},
\end{equation}
where $H_M=m\sigma_z\eta_z$, $H_N=-\varepsilon\sigma_0\eta_z$, and $T(\mathbf{k})=h_x\sigma_0\eta_x+h_y\sigma_0\eta_0$, with $h_{x,y}=2h\cos(k_{x,y}/2)$. The Pauli matrices $\sigma_i$ and $\eta_i$ act in spin and sublattice space, respectively; $m$ denotes the magnetic exchange strength, $\varepsilon$ in this model represents the electric-field-induced onsite energy asymmetry, and $h$ is the hopping amplitude. In the weak-field and small-momentum limit, diagonalizing $H(\mathbf{k})$ yields $\Delta E_S(\mathbf{k})=E_\downarrow(\mathbf{k})-E_\uparrow(\mathbf{k})\approx C(h,m,\mathbf{k})(k_y^2-k_x^2)\varepsilon$, where the coefficient $C(h,m,\mathbf{k})$ is given in the SM~\cite{SM}. This result captures both characteristic features of the electrically induced AM spin splitting: its $d$-wave momentum dependence and its linear dependence on the field-induced onsite energy asymmetry.

\begin{figure*}[t]
\includegraphics[width=0.9\textwidth]{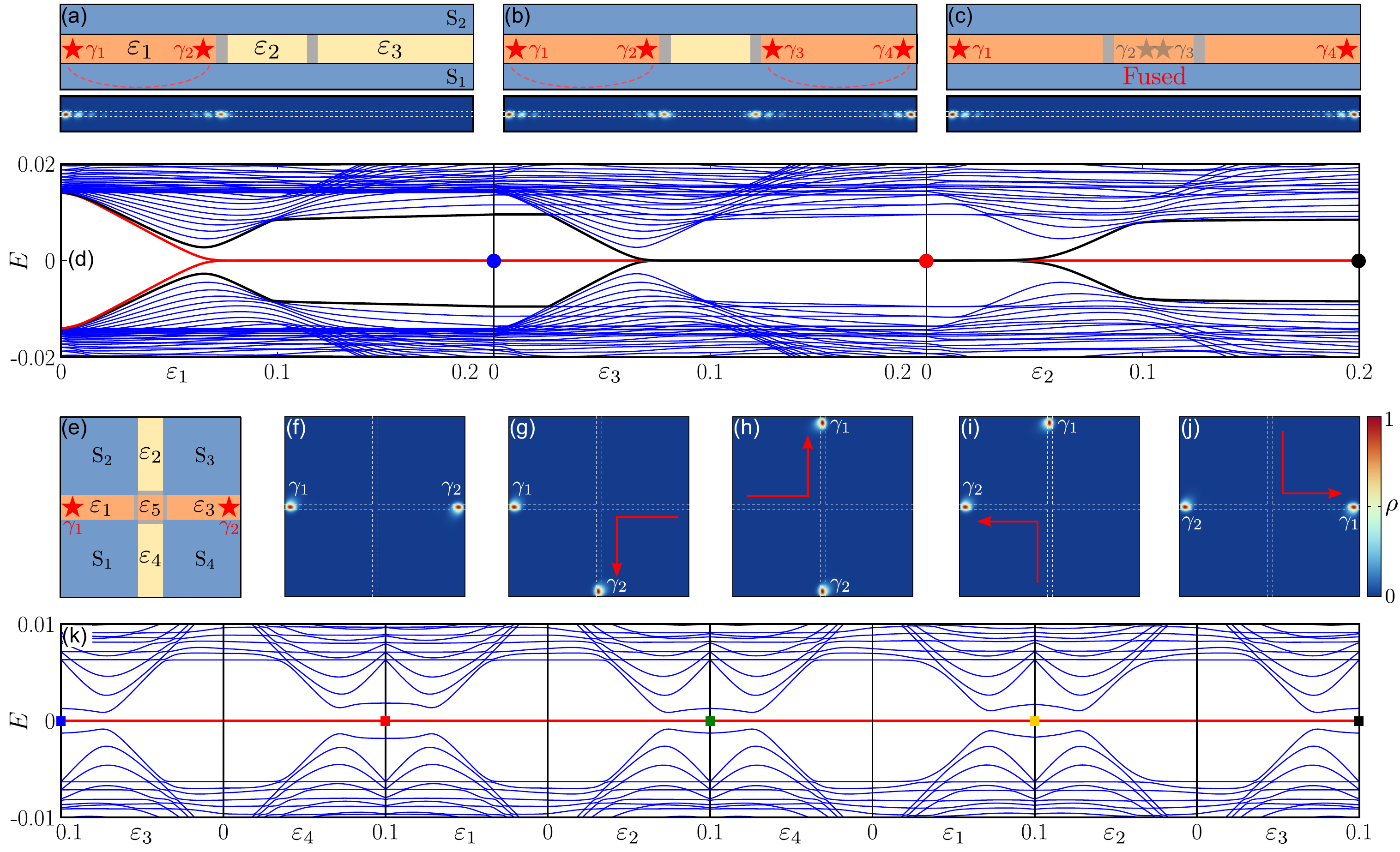}
\caption{\label{fig4}Electrically controlled Majorana fusion and braiding in EAMJJs.
(a--c) Fusion protocol (upper) and corresponding calculated MZM
probability densities (lower) in an EAMJJ controlled by three 
minigates of lengths $L_{\varepsilon_{1,3}}=160$ and 
$L_{\varepsilon_2}=80$.
(a) Creation of $(\gamma_1,\gamma_2)$ with
$(\varepsilon_1,\varepsilon_2,\varepsilon_3)
=(\varepsilon_+,\varepsilon_-,\varepsilon_-)$, where
$\varepsilon_-=0$ and $\varepsilon_+=0.2$ define trivial and
topological regions, respectively.
(b) Creation of $(\gamma_3,\gamma_4)$ by switching $\varepsilon_3$
to $\varepsilon_+$.
(c) Fusion of $\gamma_2$ and $\gamma_3$ by switching $\varepsilon_2$
to $\varepsilon_+$, leaving $\gamma_1$ and $\gamma_4$ at opposite ends
of the junction.
(d) Evolution of the energy spectrum along the fusion sequence,
with colored dots marking the configurations in (a--c).
The remaining parameters are the same as in Fig.~3(h).
(e) Cross-shaped EAMJJ for Majorana braiding, comprising four square
S regions ($S_{1-4}$) of side length $W_{S_{1-4}}=80$ with pairing
amplitudes $\Delta_{1,3}=0.3$ and $\Delta_{2,4}=0.1$, and five minigates
of lengths $L_{\varepsilon_{1,2,3,4}}=80$ and $L_{\varepsilon_5}=5$.
The phase difference between adjacent S regions is fixed at $\pi$,
with $\varepsilon_-=0$ and $\varepsilon_+=0.1$ defining trivial and
topological regions, respectively.
(f--j) Calculated MZM probability densities at successive stages of
the exchange protocol, with the topological regions reconfigured
by local gates and arrows indicating the motion of the MZMs.
(k) Evolution of the energy spectrum along the exchange path,
with colored squares marking the configurations in (f--j).
Unless otherwise specified, the parameters are the same as in Fig.~3.}
\end{figure*}

We next explore how the electrically tunable spin splitting of EAMs can be exploited to realize TSC and manipulate MZMs. We describe the EAMJJ using the Bogoliubov--de Gennes (BdG) Hamiltonian
\begin{equation}
\label{ham1}
\begin{aligned}
\mathcal{H}\left(\mathbf{k}\right) = &\left[t\left(k_{x}^{2}+k_{y}^{2}\right) -\mu\right]\sigma_{0}\tau_{z} \\
& + \lambda_{R}\left(k_{y}\sigma_{x}\tau_{z} - k_{x}\sigma_{y}\tau_{z}\right) \\
& + J(x,y,\varepsilon)\left(k_{y}^{2}-k_{x}^{2}\right)\sigma_{z}\tau_{0} \\
& + \Delta (x,y) \sigma_{0}\tau_{+} + \Delta ^{\ast} (x,y) \sigma_{0}\tau_{-},
\end{aligned}
\end{equation}
where $\sigma_i$ and $\tau_i$ are the Pauli matrices acting in spin and particle--hole space, respectively, and $\tau_\pm=(\tau_x\pm i\tau_y)/2$. The kinetic coefficient, chemical potential, and Rashba spin--orbit coupling (SOC) strength are denoted by $t$, $\mu$, and $\lambda_R$, respectively. The pairing potential $\Delta(x,y)=\Delta_i e^{\pm i\phi/2}$ is nonzero beneath the two superconducting strips, where $\Delta_i$ is the induced pairing amplitude and $\phi$ their phase difference. The AM exchange $J(x,y,\varepsilon)$ is nonzero in the gated normal region and is modeled as $J=\alpha\varepsilon$, with $\alpha$ the effective coupling coefficient. Here $\varepsilon$ denotes the local electric field controlled by mini gates. We first consider a uniform field throughout the normal region. Equation~(\ref{ham1}) is discretized on a square lattice and solved numerically using Kwant~\cite{Groth2014:NJP}. Unless otherwise specified, we use $W_{S_1}=W_{S_2}=15$, $W_N=5$, $t=1$, $\mu=0.17$, and $\lambda_R=0.2$ (see SM for the lattice Hamiltonian and computational details~\cite{SM}).

The electrically induced AM exchange breaks time-reversal symmetry $\mathcal{T}=i\sigma_y\mathcal{K}$, where $\mathcal{K}$ denotes complex conjugation, and can lift the degeneracy of the Andreev levels at $k_x=0$. Analogous to the Zeeman-driven transition in conventional PJJs~\cite{Pientka2017:PRX,Hell2017:PRL}, this splitting enables a change in superconducting topology by varying $\varepsilon$ [Fig.~\hyperref[fig3]{3(a)}]. However, protecting the end-localized MZMs requires a finite excitation gap throughout the Brillouin zone. For symmetric superconducting strips, an additional gap closing occurs at finite momentum $k_x=k_0$ at $\phi=\pi$ [Fig.~\hyperref[fig3]{3(b)}], compromising Majorana protection. This behavior can be understood from the effective time-reversal symmetry $\widetilde{\mathcal{T}}=\mathcal{M}_y\mathcal{T}$, where $\mathcal{M}_y=(y\rightarrow-y)\times i\sigma_y$ denotes the mirror symmetry. Together with particle--hole symmetry, $\widetilde{\mathcal{T}}$ places the symmetric junction in class BDI, characterized by an integer winding number $Q_{\mathbb{Z}}$ [Fig.~\hyperref[fig3]{3(a)}]. The two regions with $Q_{\mathbb{Z}}=+1$ and $-1$ are separated by a gap closing at $\phi=\pi$. Detuning $\phi$ from $\pi$ restores a finite global gap [Fig.~\hyperref[fig3]{3(c)}], allowing the emergence of MZMs localized at the ends of the normal region [Fig.~\hyperref[fig3]{3(d)}].

Alternatively, the global gap at $\phi=\pi$ can be restored by breaking $\widetilde{\mathcal{T}}$, reducing the symmetry class from BDI to D~\cite{Pientka2017:PRX}. This can be conveniently achieved by employing different superconductors or interface couplings, or by making the widths of the superconducting strips unequal. For $\Delta_1=0.3$ and $\Delta_2=0.6$, the phase diagram reveals a globally gapped topological region characterized by $Q_{\mathbb{Z}_2}=-1$ [Fig.~\hyperref[fig3]{3(e)}]. In particular, the finite-momentum gap closing at $\phi=\pi$ is lifted [Fig.~\hyperref[fig3]{3(f)}], enabling MZMs protected by a global gap [Fig.~\hyperref[fig3]{3(h)}]. A similar effect can be achieved with unequal superconducting-strip widths [Fig.~\hyperref[fig3]{3(g)}].

Identifying experimentally accessible signatures of the electrically driven changes in superconductivity is particularly important for probing MZMs~\cite{Schiela2024:PRXQuantum}. In conventional PJJs, pronounced minima in the critical-current magnitude $|I_c|$, accompanied by abrupt changes in the ground-state phase $\phi_{\mathrm{GS}}$, have been proposed and observed as signatures consistent with topological transitions~\cite{Pientka2017:PRX,Dartiailh2021:PRL,Huang2025:arxiv}. Figure~\hyperref[fig3]{3(i)} shows the current--phase relations (CPRs) of the class-D EAMJJ at different $\varepsilon$. When the first harmonic dominates, $I(\phi)\simeq I_1\sin\phi$, reversing the sign of $I_1$ changes $\phi_{\mathrm{GS}}$ from $0$ to $\pi$ or vice versa. With increasing $\varepsilon$, $|I_c|$ exhibits two pronounced minima, accompanied by $0$--$\pi$ and $\pi$--$0$ transitions of $\phi_{\mathrm{GS}}$ [Fig.~\hyperref[fig3]{3(j)}]. These features resemble those of conventional PJJs driven by a magnetic field, but are now controlled electrically.

We now exploit this symmetry-driven electrical control of TSC to design protocols for Majorana fusion and braiding~\cite{Sarma2015:npjQI,Nayak2008:RMP}. Consider a straight EAMJJ with three independently addressable mini gates [Fig.~\hyperref[fig4]{4(a)}], with $\varepsilon_-$ and $\varepsilon_+$ chosen within the trivial and topological regimes, respectively. Starting with $(\varepsilon_1,\varepsilon_2,\varepsilon_3)=(\varepsilon_+,\varepsilon_-,\varepsilon_-)$ creates a pair of MZMs $(\gamma_1,\gamma_2)$ in the left segment. Switching $\varepsilon_3$ to $\varepsilon_+$ creates a second pair $(\gamma_3,\gamma_4)$ in the right segment [Fig.~\hyperref[fig4]{4(b)}]. Finally, switching the central gate $\varepsilon_2$ to $\varepsilon_+$ connects the two topological segments, allowing $\gamma_2$ and $\gamma_3$, originally belonging to different pairs, to hybridize and fuse, while $\gamma_1$ and $\gamma_4$ remain separated at the outer ends [Fig.~\hyperref[fig4]{4(c)}]. This reconfiguration of the original Majorana pairings provides the basis for a nontrivial fusion protocol~\cite{Zhou2022:NC,Aasen2016:PRX}. The evolution of the energy spectrum [Fig.~\hyperref[fig4]{4(d)}] reveals the successive emergence of the two Majorana pairs and the lifting of the inner pair from zero energy upon fusion. With appropriate parity initialization, measuring the parity of the fused pair would enable a test of the non-Abelian fusion rule~\cite{Zhou2022:NC,Microsoft2025:Nature,Van2026:Nature}.

To enable braiding, we extend this control principle to a cross-shaped EAMJJ with five independently addressable mini gates $\varepsilon_{1\text{--}5}$ and pairing potentials $\Delta(x,y)=\Delta_i e^{i\phi_i}$ in the four superconducting regions [Fig.~\hyperref[fig4]{4(e)}]. Starting with $\gamma_1$ and $\gamma_2$ at opposite ends of the horizontal junction [Fig.~\hyperref[fig4]{4(f)}], sequential gate operations move $\gamma_2$ to the lower terminal, $\gamma_1$ to the upper terminal, $\gamma_2$ to the left terminal, and finally $\gamma_1$ to the right terminal [Figs.~\hyperref[fig4]{4(g)}--\hyperref[fig4]{4(j)}], exchanging their initial positions. Remarkably, throughout the exchange, the two MZMs remain separated from excited states by a finite gap [Fig.~\hyperref[fig4]{4(k)}], providing a prerequisite for adiabatic braiding. Establishing the corresponding non-Abelian statistics requires tracking the evolution within the Majorana subspace~\cite{Sarma2015:npjQI,Nayak2008:RMP}. The ability to individually address junction branches electrically, without an applied Zeeman field, makes EAMJJs promising building blocks for more complex Majorana networks.

Our findings establish symmetry-driven electrical control of spin splitting as a route to realizing TSC and designing Majorana fusion and braiding protocols without an applied Zeeman field. By translating the electric-field response of AMs into spatially programmable superconducting topology, EAMJJs complement conventional chemical-potential-based approaches to manipulating MZMs. The implications of this mechanism extend beyond the junctions considered here. The growing family of EAMs, together with the possibility of imparting AM spin splitting to otherwise nonmagnetic materials via the altermagnetic proximity effect~\cite{Zhu2026:PRL}, opens opportunities for realizing this control principle in diverse superconducting heterostructures~\cite{Amundsen2024:RMP} and complex Majorana networks~\cite{Zhou2020:PRL,Huang2025:arxiv}. Beyond TSC, symmetry-driven electrical modulation of spin splitting could enable versatile functionalities in spin-dependent electronics~\cite{Jungwirth2026:Nature,Zhu2025:arxiv,Zutic2004:RMP}, magnon devices~\cite{Liang2026:arxiv,Song2026:arxiv} valley polarization~\cite{JunweiliuNC2021,Chen2026:arxiv}, and other emergent topological phenomena~\cite{Fu2026:PRL,Antonenko2025:PRL,Vijayvargia2025:PRL}. These prospects highlight the versatility of magnetoelectric coupling in AMs for bridging the design of quantum materials and the electrical manipulation of quantum states.

\begin{acknowledgments}
This work is supported by the Zhejiang Provincial Natural Science Foundation of China (LR25A040001), the Zhejiang Provincial Leading Innovative and Entrepreneurial Team Project (2025R01017), the National Natural Science Foundation of China (12474155, 12688201), and the Zhejiang Leading Goose Project (2026C02A2013(SD2)). The computational resources were provided by the High Performance Computing Platform at the Eastern Institute of Technology, Ningbo.

Wei Tu, Richang Huang, and Ziye Zhu contributed equally to this work.
\end{acknowledgments}

\bibliography{EAMJJ_maintext_bib_20261203}

\end{document}